%% file: main.tex
\documentclass[10pt]{article}
\usepackage[preprint]{tmlr}    

\input{math_commands.tex}

\usepackage{hyperref}
\usepackage{url}
\usepackage{booktabs}
\usepackage{graphicx}
\usepackage{xcolor}
\usepackage{multirow}

\author{Seongwoo Choi \\ University of Pennsylvania \\ \texttt{swchoi94@seas.upenn.edu}}

\def\month{MM}
\def\year{YYYY}
\def\openreview{\url{https://openreview.net/forum?id=XXXX}}

\newcommand{\coderepo}{https://github.com/swchoi1994/kv-cache-compression}

\title{KV Cache Compression Composes in Stored Memory but Not in Peak: An Empirical Study of Quantization and Token Eviction on Edge Hardware}

\begin{document}

\maketitle

\begin{abstract}
The key-value (KV) cache is the primary memory bottleneck in autoregressive LLM inference, and two compression families address it: \emph{quantization} (reducing per-entry bit-width) and \emph{token eviction} (removing less important entries). Their savings are widely assumed to compose. We test that assumption on four open-weight models spanning two KV head counts and three layer counts---Llama~3.1-8B, Mistral-7B, Qwen3-8B and GLM-4-9B---measuring peak memory and throughput on all four and output quality on two, on Apple M1~Max with MLX.

Our central methodological finding is that a compression ratio must be measured rather than inferred from bit-width. The 3-bit quantizer we evaluate is credited with ${\sim}5\times$ stored compression; measured, the implementation available to us achieves 1.12--1.78$\times$, and most of what its cache holds is a Johnson--Lindenstrauss sketch the runtime never reads. Its own byte accounting raised an exception on every call, so nothing could have caught this. We release the tool that measures what a cache stores and what it allocates.

Substantively, token eviction reduces peak memory by up to 40\% at 4K context, but that saving falls to 17\% on GLM-4's 2-KV-head geometry and reverses at short contexts. Eviction's quality cost is steeply budget-dependent: at a 64-token budget both evictors drive GSM8K to 0.0\%, while at the 256-token budget our memory results use, no difference from baseline is resolvable on Llama and Mistral loses a measurable 19--21 points on GSM8K. Finally, the two families compose in stored memory (29.56$\times$ at 4K) but not in peak memory, where a cache doing both is 6\% \emph{worse} than eviction alone---once eviction has run, the tokens quantization would have compressed best are already gone.
\end{abstract}

\section{Introduction}
\label{sec:intro}

During autoregressive generation with transformer-based large language models (LLMs)~\citep{vaswani2017attention}, each layer stores key and value tensors for all previously generated tokens to avoid redundant computation. For a model with $L$ layers, $H$ attention heads, head dimension $d$, and sequence length $s$, this key-value (KV) cache requires $2 \times L \times H \times d \times s$ elements. At FP16 precision, a Llama~3.1-8B model at 16K context allocates roughly 2.8\,GB for the KV cache alone---comparable to the model weights at 4-bit quantization. At production scale, the KV cache becomes the dominant memory bottleneck~\citep{kwon2023vllm, li2024kvcache_survey}.

Two families of methods address this bottleneck. \textbf{Quantization methods} reduce the bit-width of each cache entry: TurboQuant~\citep{turboquant2026} reports ${\sim}5\times$ compression at 3~bits, KIVI~\citep{liu2024kivi} reaches 2~bits, and GEAR~\citep{kang2024gear} combines low-rank approximation with quantization. \textbf{Token eviction methods} discard less important entries entirely: H2O~\citep{zhang2023h2o} retains ``heavy hitter'' tokens with high cumulative attention, and StreamingLLM~\citep{xiao2024streamingllm} maintains attention sinks plus a sliding window of recent tokens.

These families are orthogonal in principle: quantization reduces per-token size while eviction reduces token count. A natural hypothesis is that their savings compose multiplicatively---3-bit quantization ($5\times$) with 50\% eviction should yield $10\times$ compression. We set out to test this hypothesis empirically, and report below both what we measured and where that attempt failed. Our study makes three contributions:

\begin{enumerate}
    \item We \textbf{measure what a compressed KV cache actually stores}, which this literature normally infers from bit-width. For the TurboQuant implementation available to us the measured ratio is 1.12--1.78$\times$, not the ${\sim}5\times$ its 3-bit width implies, and its peak memory exceeds the uncompressed baseline from 2K context upward (Section~\ref{sec:stored_vs_peak}). Obtaining that number meant distinguishing what the cache holds from what the runtime allocates: a Johnson--Lindenstrauss sketch accounts for most of the stored bytes and is never materialised. We release the measurement tool, since the library's own accounting raised an exception on every call and so could not have caught either figure.

    \item We show that \textbf{token eviction dominates quantization} on peak memory and throughput for single-user edge inference (Section~\ref{sec:standalone}), and that its quality cost is \textbf{steeply budget-dependent} (Section~\ref{sec:quality}). At 64 tokens both evictors take GSM8K to 0.0\% and cut MMLU by 22--37 points; at the 256-token budget the memory results use, MMLU is to within a margin our sample sizes cannot separate from zero on Llama, while Mistral loses a measurable 19--21 points on GSM8K. Eviction's damage is predominantly a loss of well-formed output rather than of reasoning: among responses that still yield an extractable answer, MMLU falls by only 7--9 points.

    \item We \textbf{measure whether the two families compose}, and find that the answer depends on which memory is being counted (Section~\ref{sec:combined}). Stored savings compose without interference: the composed cache reaches 29.56$\times$ at 4K, and quantization delivers 1.87$\times$ on the 260 tokens eviction leaves, marginally better than the 1.78$\times$ it achieves on the full cache. Peak memory does not follow, running 6\% worse than eviction alone at 2K and 4K. Reaching this required first repairing a silent failure in which installing one cache class overwrote the other, so the configuration labelled ``combined'' had applied only eviction; the exact agreement of its numbers with eviction alone is what revealed it.
\end{enumerate}

All experiments use four open-weight models on Apple M1~Max (64\,GB) with MLX: Llama~3.1-8B-Instruct, Mistral-7B-Instruct-v0.3, Qwen3-8B, and GLM-4-9B. These models cover two different KV head counts (2 and 8) and three different layer counts (32, 36, 40), letting us isolate how cache geometry affects compression behavior. We evaluate TurboQuant (3-bit), StreamingLLM, and H2O, measuring peak memory across four context lengths (512--4K tokens) on all four models, and output quality on MMLU (300 samples) and GSM8K (100 samples) on Llama and Mistral. Code, experiment configurations, and all raw result files are available at \url{\coderepo}.

\section{Background}
\label{sec:background}

\subsection{KV Cache Memory}

The KV cache for an $L$-layer transformer with $n_\text{kv}$ key-value heads and head dimension $d$ stores:
\begin{equation}
    \text{KV\_bytes} = 2 \times L \times n_\text{kv} \times d \times s \times b
    \label{eq:kv_size}
\end{equation}
where $s$ is the sequence length and $b$ is bytes per element (2 for FP16). Quantization reduces $b$; eviction reduces $s$.

\subsection{Quantization: TurboQuant}

TurboQuant~\citep{turboquant2026} applies random orthogonal rotation to KV cache entries, transforming them into a distribution amenable to scalar quantization. Lloyd-Max optimal quantization then compresses entries to 3~bits per element ($b = 0.375$), reported as achieving ${\sim}5\times$ stored compression with near-zero accuracy loss. Section~\ref{sec:stored_vs_peak} measures what the implementation we use actually stores, which is not that. During attention computation, the compressed cache must be \emph{decompressed} back to FP16 for the dot-product, creating temporary buffers that affect peak memory.

\subsection{Token Eviction: StreamingLLM and H2O}

\textbf{StreamingLLM}~\citep{xiao2024streamingllm} retains two token sets: \emph{attention sinks} (typically the first 4 tokens, which receive disproportionate attention regardless of content) and a \emph{sliding window} of the most recent tokens. All intermediate tokens are evicted. Given a budget of $B$ tokens, it keeps $n_\text{sink} + (B - n_\text{sink})$ recent tokens.

\textbf{H2O}~\citep{zhang2023h2o} retains tokens with the highest cumulative attention scores (``heavy hitters'') alongside a window of recent tokens. The budget is split between a heavy-hitter buffer and a recent-token buffer. In our implementation, we use key L2-norm as a proxy for attention importance, which avoids requiring access to attention weights inside the cache.

\subsection{Combining Strategies}

When quantization (compression ratio $r_q$) and eviction (retention ratio $r_e$) are applied jointly, the theoretical combined cache size is:
\begin{equation}
    \text{Combined\_bytes} = \text{KV\_bytes}_\text{FP16} \times \frac{r_e}{r_q}
    \label{eq:combined}
\end{equation}
For example, $5\times$ quantization with 50\% eviction should yield $10\times$ compression. This paper tests whether that multiplicative relationship holds in practice. Section~\ref{sec:combined} reports that it holds for \emph{stored} memory and fails for \emph{peak} memory, and why the two diverge.

\section{Experimental Setup}
\label{sec:setup}

\subsection{Models and Hardware}

We evaluate four open-weight models with 4-bit weight quantization (MLX community format), chosen to span a range of KV cache geometries: \textbf{Llama~3.1-8B-Instruct}~\citep{grattafiori2024llama3} (32 layers, 32 query heads, 8~KV heads, $d{=}128$), \textbf{Mistral-7B-Instruct-v0.3}~\citep{jiang2023mistral} (32 layers, 32 query heads, 8~KV heads, $d{=}128$), \textbf{Qwen3-8B}~\citep{qwen3_2025} (36 layers, 32 query heads, 8~KV heads, $d{=}128$), and \textbf{GLM-4-9B}~\citep{glm4_2024} (40 layers, 32 query heads, 2~KV heads, $d{=}128$). All four models use grouped-query attention (GQA), but at different ratios: 4:1 for Llama, Mistral, and Qwen3, and 16:1 for GLM-4. The 16:1 ratio means GLM-4's KV cache is roughly 4$\times$ smaller per token than the others, an important factor for the cross-architecture findings in Section~\ref{sec:cross_arch}. All experiments run on \textbf{Apple M1~Max} with 64\,GB unified memory under the \textbf{MLX~0.31} framework.

\subsection{Compression Methods}

Our \textbf{baseline} uses the standard FP16 KV cache with no compression, serving as the reference point for all comparisons. This represents the default behavior of \texttt{mlx\_lm}'s generation pipeline, where each token's key-value pairs are stored at full 16-bit precision.

For \textbf{quantization}, we evaluate TurboQuant at 3-bit precision via the \texttt{turboquant\_mlx} community library. TurboQuant applies a random orthogonal rotation (PolarQuant) followed by Lloyd-Max optimal scalar quantization, achieving a theoretical ${\sim}5\times$ compression of stored cache entries. We encountered an incompatibility between the library's module-level monkey-patching and MLX~0.31's model-level \texttt{make\_cache()} API, which we resolved by patching the model instance directly (see Appendix~\ref{app:integration}). We configure the first 128 tokens as FP16 sinks, following the original TurboQuant recommendation to preserve attention sink precision.

For \textbf{token eviction}, we evaluate two representative methods. \textbf{StreamingLLM} maintains $n_\text{sink}=4$ attention sink tokens and a sliding window of recent tokens, with a total budget of 260 tokens for memory experiments and 64 tokens (4 sinks + a 60-token window) for quality experiments. \textbf{H2O} (Heavy-Hitter Oracle) splits its budget between a heavy-hitter buffer and a recent-token buffer, using key L2-norm as a proxy for cumulative attention importance. We use budgets of 256 tokens (128 heavy + 128 recent) for memory experiments and 64 tokens (32 + 32) for quality experiments. The quality budget is deliberately smaller than the memory budget, and Section~\ref{sec:quality} reports both why and at what interpretive cost: 0-shot MMLU and GSM8K produce sequences short enough that a 256-token budget evicts on only 5\% of MMLU items, and an earlier 512-token run evicted nothing at all.

For \textbf{combined compression}, we apply StreamingLLM eviction first, reducing the token count, and then apply TurboQuant to quantize the remaining cache entries. This ordering reflects the natural deployment strategy: evict irrelevant tokens before investing computation in compressing the survivors.

\subsection{Memory Measurement}

We measure \textbf{peak KV delta}: the difference between peak GPU memory (\texttt{mx.metal.get\_peak\_memory()}) and active memory before inference begins. This captures all memory allocated during inference beyond the model weights, including KV cache, attention buffers, and temporary decompression tensors. We report this metric rather than theoretical cache size because it reflects the actual memory constraint practitioners face on edge hardware.

We note that this measurement \emph{overestimates} KV cache size due to MLX allocator overhead (buffer alignment, computation intermediates). Table~\ref{tab:kv_scaling} shows the gap between theoretical KV size (Eq.~\ref{eq:kv_size}) and measured KV delta. The offset ranges from 580 to 824\,MB, varying with context length due to computation intermediates that scale with sequence length. Because this overhead affects all methods equally, \emph{relative} comparisons between methods remain valid, even though absolute values overstate KV cache size.

All experiments in this paper draw on three measurement sweeps, which we distinguish explicitly because their protocols differ. The \textbf{primary sweep} (5 runs per configuration, full generation, Llama and Mistral, 512--4K) supplies Tables~\ref{tab:standalone} and~\ref{tab:throughput}. A \textbf{long-context sweep} (2 runs, one generated token) reaches 8K and 16K and supplies Table~\ref{tab:kv_scaling}. A \textbf{combined-method sweep} (2 runs) is the only experiment containing the StreamingLLM~+~TurboQuant configuration and supplies that row of Table~\ref{tab:combined}. Results for Qwen3 and GLM-4 are single runs per configuration under the primary sweep's protocol. Every number in these tables is generated from the raw result files by \texttt{experiments/make\_paper\_tables.py} in the released code, so the tables cannot drift from the underlying measurements.

\begin{table}[t]
\caption{KV cache memory scaling for Llama~3.1-8B at FP16. Theoretical values from Eq.~\ref{eq:kv_size} at the actual prompt length; measured peak KV delta from MLX on M1~Max. The offset reflects allocator overhead and computation intermediates. These figures come from a separate long-context sweep (2 runs per configuration, one generated token) that is the only experiment reaching 8K and 16K; its prompts are a few tokens longer than those used in Tables~\ref{tab:standalone} and~\ref{tab:throughput}, which accounts for the small differences in the baseline values (e.g., 647 vs.\ 638\,MB at ${\sim}512$ tokens).}
\label{tab:kv_scaling}
\begin{center}
\begin{tabular}{rcccc}
\toprule
\textbf{Context} & \textbf{Theoretical} & \textbf{Measured} & \textbf{Offset} & \textbf{Prefill} \\
\textbf{(tokens)} & \textbf{(MB)} & \textbf{(MB)} & \textbf{(MB)} & \textbf{(tok/s)} \\
\midrule
529 & 66 & 647 & 580 & 148 \\
1{,}042 & 130 & 895 & 765 & 175 \\
2{,}066 & 258 & 994 & 736 & 212 \\
4{,}114 & 514 & 1{,}338 & 824 & 227 \\
8{,}210 & 1{,}026 & 1{,}778 & 752 & 227 \\
16{,}402 & 2{,}050 & 2{,}785 & 735 & 203 \\
\bottomrule
\end{tabular}
\end{center}
\end{table}

\subsection{Quality Evaluation}
\label{sec:setup_quality}

We evaluate output quality on two benchmarks that probe complementary capabilities. \textbf{MMLU}~\citep{hendrycks2021mmlu} measures factual knowledge retrieval across 57 subjects; performance depends on whether the model can access the correct factual association from its weights, making it sensitive to precision loss that corrupts stored knowledge. We evaluate 300 items 0-shot, sampled across all 57 subjects: the sampler walks the subjects round-robin with a deterministic shuffle inside each, so the subset spreads over the whole benchmark. This matters because \texttt{cais/mmlu}'s test split is ordered by subject. An earlier version of these experiments took the first 300 rows, which covers roughly three subjects from the head of the alphabet---abstract algebra among them, one of the harder ones---and produced accuracies that are not comparable either to the figures reported here or to published whole-benchmark numbers. Every MMLU figure in this paper comes from the stratified sample. \textbf{GSM8K}~\citep{cobbe2021gsm8k} measures multi-step mathematical reasoning (100-sample subset, 0-shot chain-of-thought); performance depends on the model's ability to chain multiple correct reasoning steps, making it sensitive to error accumulation across the sequential generation process.

\textbf{Scoring procedure.} MMLU is scored by raw completion rather than through each model's chat template, and answers are extracted by a ladder of cues that records which one fired. Both choices were forced by measurement; Appendix~\ref{app:scoring} gives them and the evidence behind them.

We deliberately use 0-shot rather than few-shot evaluation for two reasons. First, few-shot examples consume cache budget, so an evictor would discard some or all of the demonstrations, conflating the effect of compression with the effect of lost demonstrations. Second, 0-shot evaluation isolates the cache compression effect from prompt engineering effects. The cost of this choice is that 0-shot prompts are short: an MMLU item reaches a median of 77 tokens and a GSM8K item 375 tokens including its chain-of-thought generation. An earlier version of these experiments paired 0-shot prompting with a 512-token eviction budget, which is above almost every sequence either benchmark produces, so the eviction configurations discarded nothing and reduced exactly to the baseline. We re-ran them at a 64-token budget, which fires on 65\% of MMLU items and every GSM8K item. Section~\ref{sec:quality} reports the re-run and is explicit about which of its findings transfer to the larger budget used in the memory experiments.

\section{Results}
\label{sec:results}

\subsection{Standalone Methods: Eviction Outperforms Quantization}
\label{sec:standalone}

Tables~\ref{tab:standalone} and~\ref{tab:throughput} present peak KV delta and prefill throughput for each standalone method across four context lengths---peak memory for all four models, throughput for Llama and Mistral, the two models on which we ran the full 5-run protocol. Two patterns emerge consistently across architectures.

\begin{table}[t]
\caption{Peak KV delta (MB) for standalone compression methods on four models (MLX, M1~Max 64\,GB). Llama and Mistral cells are means over 5 runs; Qwen3 and GLM-4 cells are single runs. Run-to-run spread on the 5-run cells is below 8\,MB everywhere. Percentages are savings vs.\ the same model's baseline: $+$ indicates lower peak memory, $-$ indicates a peak memory \emph{increase}; differences under 2\% are omitted. One of the five Mistral~+~TurboQuant runs at 2K recorded a 4.4\,MB KV delta---an instrumentation failure inconsistent with the other four runs, which each recorded 1{,}476\,MB---and is excluded; the exclusion is applied automatically by the table-generation script. CRASH for GLM-4~+~TurboQuant: Metal out-of-memory error during decompression on the 40-layer model.}
\label{tab:standalone}
\begin{center}
\begin{tabular}{llrrrr}
\toprule
\textbf{Model} & \textbf{Method} & \textbf{512} & \textbf{1K} & \textbf{2K} & \textbf{4K} \\
\midrule
\multirow{4}{*}{\rotatebox{90}{\small Llama-8B}}
& FP16 (baseline)     & 638 & 889 & 994 & 1{,}338 \\
& StreamingLLM (260)  & 607 \small{(+5\%)} & 886 & 782 \small{(+21\%)} & \textbf{804} \small{(+40\%)} \\
& H2O (256)           & 617 \small{(+3\%)} & 767 \small{(+14\%)} & 791 \small{(+20\%)} & \textbf{814} \small{(+39\%)} \\
& TurboQuant (3-bit)  & \textbf{410} \small{(+36\%)} & 781 \small{(+12\%)} & 1{,}476 \small{(--49\%)} & 1{,}989 \small{(--49\%)} \\
\midrule
\multirow{4}{*}{\rotatebox{90}{\small Mistral-7B}}
& FP16 (baseline)     & 635 & 889 & 994 & 1{,}338 \\
& StreamingLLM (260)  & 607 \small{(+4\%)} & 886 & 782 \small{(+21\%)} & \textbf{811} \small{(+39\%)} \\
& H2O (256)           & 617 \small{(+3\%)} & 767 \small{(+14\%)} & 791 \small{(+20\%)} & \textbf{814} \small{(+39\%)} \\
& TurboQuant (3-bit)  & \textbf{413} \small{(+35\%)} & 781 \small{(+12\%)} & 1{,}476 \small{(--49\%)} & 1{,}989 \small{(--49\%)} \\
\midrule
\multirow{4}{*}{\rotatebox{90}{\small Qwen3-8B}}
& FP16 (baseline)     & 654 & 855 & 977 & 1{,}355 \\
& StreamingLLM (260)  & 652 & 865 & 901 \small{(+8\%)} & \textbf{901} \small{(+34\%)} \\
& H2O (256)           & 658 & 769 \small{(+10\%)} & 829 \small{(+15\%)} & \textbf{853} \small{(+37\%)} \\
& TurboQuant (3-bit)  & \textbf{454} \small{(+31\%)} & 822 \small{(+4\%)} & 1{,}555 \small{(--59\%)} & 2{,}074 \small{(--53\%)} \\
\midrule
\multirow{4}{*}{\rotatebox{90}{\small GLM-4-9B}}
& FP16 (baseline)     & 870 & 897 & 959 & 1{,}062 \\
& StreamingLLM (260)  & 994 \small{(--14\%)} & 1{,}012 \small{(--13\%)} & 877 \small{(+9\%)} & 883 \small{(+17\%)} \\
& H2O (256)           & 996 \small{(--14\%)} & 1{,}012 \small{(--13\%)} & 879 \small{(+8\%)} & 883 \small{(+17\%)} \\
& TurboQuant (3-bit)  & CRASH & CRASH & CRASH & CRASH \\
\bottomrule
\end{tabular}
\end{center}
\end{table}

\begin{table}[t]
\caption{Prefill throughput (tok/s) for standalone compression methods, mean $\pm$ standard deviation over the same 5 runs per configuration as Table~\ref{tab:standalone}. TurboQuant incurs a 2.6--4.2$\times$ slowdown due to Python-level decompression. Eviction methods track the baseline at $\geq$1K context. At 512 tokens, run-to-run variation on the uncompressed methods ($\pm$28--79\,tok/s, attributable to thermal behaviour on a passively-measured laptop) exceeds the differences between methods, so we draw no conclusions from that column.}
\label{tab:throughput}
\begin{center}
\begin{tabular}{llrrrr}
\toprule
\textbf{Model} & \textbf{Method} & \textbf{512} & \textbf{1K} & \textbf{2K} & \textbf{4K} \\
\midrule
\multirow{4}{*}{\rotatebox{90}{\small Llama-8B}}
& FP16 (baseline)     & 241 \small{$\pm$57} & 240 \small{$\pm$12} & 266 \small{$\pm$6} & 272 \small{$\pm$4} \\
& StreamingLLM (260)  & 213 \small{$\pm$42} & 246 \small{$\pm$7} & 274 \small{$\pm$7} & 277 \small{$\pm$11} \\
& H2O (256)           & 200 \small{$\pm$49} & 225 \small{$\pm$7} & 255 \small{$\pm$5} & 325 \small{$\pm$15} \\
& TurboQuant (3-bit)  & 88 \small{$\pm$2} & 74 \small{$\pm$3} & 70 \small{$\pm$3} & 65 \small{$\pm$1} \\
\midrule
\multirow{4}{*}{\rotatebox{90}{\small Mistral-7B}}
& FP16 (baseline)     & 270 \small{$\pm$79} & 237 \small{$\pm$6} & 255 \small{$\pm$3} & 274 \small{$\pm$6} \\
& StreamingLLM (260)  & 221 \small{$\pm$28} & 245 \small{$\pm$4} & 275 \small{$\pm$2} & 281 \small{$\pm$4} \\
& H2O (256)           & 214 \small{$\pm$30} & 245 \small{$\pm$3} & 271 \small{$\pm$2} & 291 \small{$\pm$3} \\
& TurboQuant (3-bit)  & 105 \small{$\pm$1} & 81 \small{$\pm$3} & 70 \small{$\pm$1} & 67 \small{$\pm$1} \\
\bottomrule
\end{tabular}
\end{center}
\end{table}

\textbf{Eviction methods scale with context length.} Both eviction methods save more peak memory as context grows, reaching ${\sim}40$\% at 4K on both models (Table~\ref{tab:standalone}). The magnitude follows from the fixed eviction budget combined with the measurement offset of Section~\ref{sec:setup}: trimming a context of $s$ tokens to a budget of $B$ frees roughly $(s-B)$ tokens' worth of FP16 cache, which is then divided by a peak KV delta that includes 580--824\,MB of allocator overhead. At 512 tokens this predicts ${\sim}5$\% savings (33\,MB freed against a 638\,MB delta), at 2K ${\sim}23$\%, and at 4K ${\sim}36$\%---matching the measured 4.9\%, 21.3\% and 39.9\% for StreamingLLM, and 3.4\%, 20.4\% and 39.1\% for H2O. The small savings at 512 tokens therefore reflect the size of the cache relative to fixed overhead, not an absence of eviction: with a 260-token budget, roughly half the context is still evicted at that length.

\begin{figure}[t]
\begin{center}
\includegraphics[width=\linewidth]{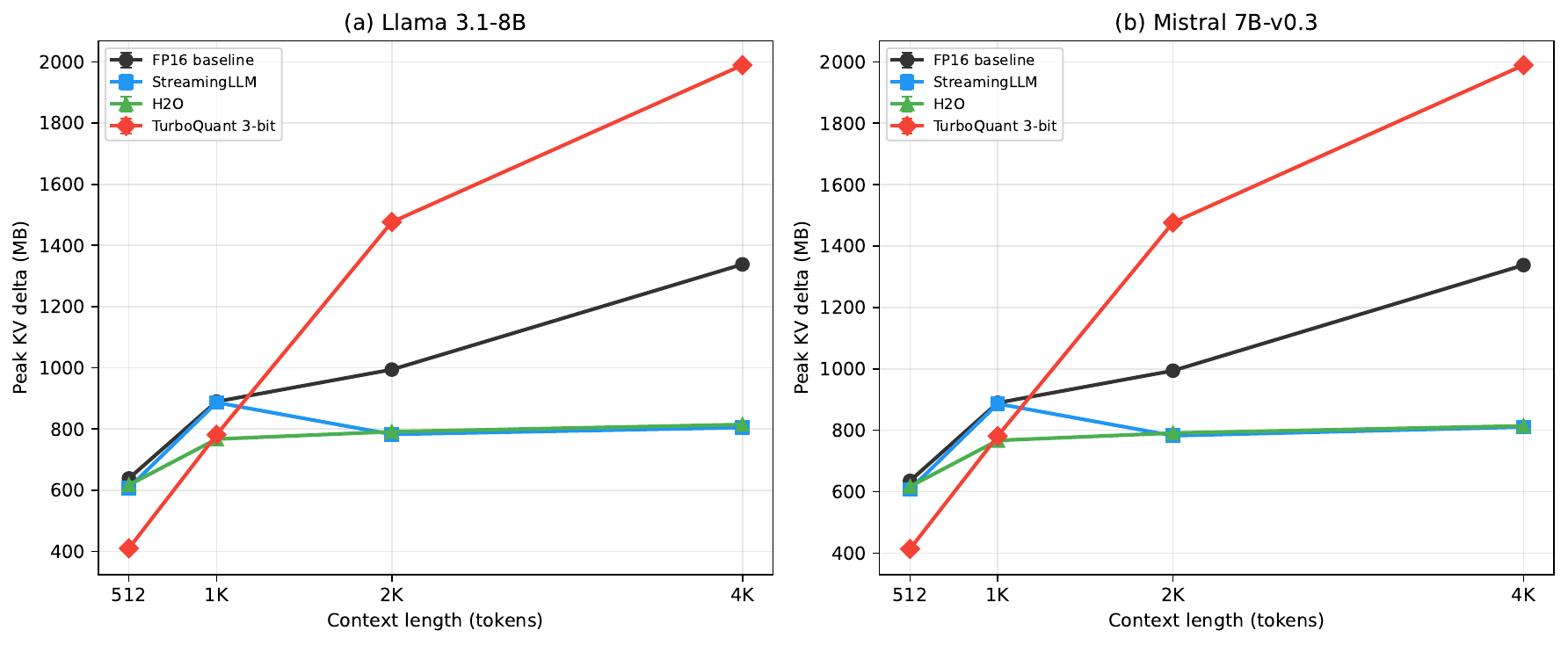}
\end{center}
\caption{Peak KV delta vs.\ context length for each compression method on (a)~Llama~3.1-8B and (b)~Mistral-7B, the two models that share an identical 8-KV-head, 32-layer GQA configuration. Eviction methods (StreamingLLM, H2O) show increasing savings with context length in both models, with the exception of the StreamingLLM point at 1K discussed in Section~\ref{sec:standalone}; TurboQuant crosses above baseline at $\geq$2K context. Error bars show $\pm 1$ standard deviation over 5 runs. Cross-architecture results for Qwen3-8B and GLM-4-9B are reported in Table~\ref{tab:standalone} and Section~\ref{sec:cross_arch}.}
\label{fig:main}
\end{figure}

One cell departs from this pattern. At 1K, the same arithmetic predicts ${\sim}11$\% savings, which H2O delivers (13.8\%), but StreamingLLM saves only 0.3\%---886\,MB against an 889\,MB baseline, a difference indistinguishable from no eviction at all. The deviation appears identically on Llama and Mistral and at no other context length, so it is reproducible rather than noise, and it is visible as the upward excursion of the StreamingLLM curve in Figure~\ref{fig:main}. We report it rather than smooth it over: we do not have an explanation consistent with the other three contexts, and the most likely one is that our StreamingLLM cache fails to trim at this particular context length rather than anything intrinsic to the method. Readers should treat the StreamingLLM 1K measurement as unreliable; the 2K and 4K results, where the method behaves as predicted and agrees with H2O, carry the argument of this section.

Eviction carries no measurable throughput cost at the context lengths where it saves memory: at $\geq$1K, StreamingLLM runs 2--8\% \emph{faster} than the baseline on both models, and H2O ranges from 6\% slower to 20\% faster (Table~\ref{tab:throughput}). This is expected, since eviction removes tokens from the attention computation rather than adding work per remaining token; the residual spread is comparable to the run-to-run variation of the baseline itself. We therefore claim only that eviction is throughput-neutral, not that it is reliably faster. The near-identical results across Llama and Mistral (e.g., 804 vs.\ 811\,MB for StreamingLLM at 4K) confirm that eviction behavior depends on cache budget rather than model-specific attention patterns at this scale.

\textbf{Quantization has mixed peak-memory results and severe throughput cost.} TurboQuant achieves the best single-method peak savings at 512 tokens (+35--36\%) but \emph{increases} peak memory by 49\% at $\geq$2K context on Llama and Mistral, and by up to 59\% on Qwen3. This non-monotonic behavior stems from the decompression overhead: at each generation step, the entire compressed cache must be decompressed to FP16 for the attention dot-product, allocating temporary buffers proportional to the uncompressed cache size. At short contexts, the compressed cache is small enough that these buffers fit within the memory already allocated; at longer contexts, the decompression buffers exceed the savings from compression. The throughput penalty is severe: 65~tok/s vs.\ 272~tok/s at 4K ($4.2\times$ slower on Llama, and 2.6--4.2$\times$ slower across the contexts and models we measured), driven by Python-level decompression in the \texttt{turboquant\_mlx} implementation. While optimized Metal or CUDA kernels could reduce this overhead, the fundamental tradeoff between stored compression and decompression working memory remains. One caveat attaches to the explanation rather than the figures. Decompression buffers are only part of it: TurboQuant compresses stored cache by just 1.12--1.78$\times$ (Section~\ref{sec:stored_vs_peak}), so there is far less stored saving to offset those buffers than a 3-bit width suggests. The figures themselves are re-measured and reproduce to within run-to-run variation.

Figure~\ref{fig:main} visualizes these results side by side for Llama and Mistral. The eviction methods (blue, green) form a flat band around 800\,MB regardless of context length, while TurboQuant (red) crosses above the baseline (black) near 1K tokens and diverges sharply upward. The striking similarity between panels~(a) and~(b) confirms that these patterns are determined by GQA geometry rather than model-specific learned representations: both models share the same 8-KV-head, 32-layer configuration. Section~\ref{sec:cross_arch} examines what happens when those geometric parameters vary.

\subsection{Stored vs.\ Peak Memory: Why Quantization Can Backfire}
\label{sec:stored_vs_peak}

This section was written to report a gap between \emph{stored} compression and \emph{peak} memory: the metric prior work reports against the metric an edge device is bound by. Measuring the first of those two metrics, which we had not previously done, showed the premise was wrong for the implementation we use. Table~\ref{tab:stored_vs_peak} reports both, measured together.

\begin{table}[t]
\caption{Stored vs.\ peak memory for TurboQuant 3-bit on Llama~3.1-8B, measured by \texttt{experiments/measure\_stored\_vs\_peak.py}. Both columns come from the same prefill, with every array in the cache forced to materialise before it is weighed: MLX is lazy, and an unevaluated array reports its shape without having allocated anything. \textbf{TQ stored} is the bytes the TurboQuant cache actually holds and reads; \textbf{BL stored} is the FP16-equivalent size of the same tokens, which is also the numerator of the ratio. The baseline's own allocation sits a constant 32\,MB above that figure at these prompt lengths, because the 256-token stepping noted below leaves 247 padding slots. \textbf{Ratio} is FP16-equivalent over TQ stored, so above 1 compresses and below 1 stores more than the tensors it replaces. \textbf{TQ sketch} is the Johnson--Lindenstrauss data the cache allocates but inference never reads, excluded from the ratio because MLX never materialises it. The FP16 baseline measures at exactly $1.000\times$ at context lengths that are exact multiples of 256, which is the control on the measurement; MLX's \texttt{KVCache} allocates in 256-token steps, so at other lengths it holds more slots than tokens. All figures are MB ($10^6$ bytes). The peak columns agree with the Llama rows of Table~\ref{tab:standalone}, re-measured for this purpose. TurboQuant compresses stored cache by 1.12--1.78$\times$, well short of the $16/3$ its bit-width implies, while its peak KV delta exceeds the baseline's from 2K upward. See Section~\ref{sec:stored_vs_peak}.}
\label{tab:stored_vs_peak}
\begin{center}
\begin{tabular}{rcccccc}
\toprule
\textbf{Context} & \textbf{BL stored} & \textbf{TQ stored} & \textbf{TQ} & \textbf{TQ sketch} & \textbf{BL peak} & \textbf{TQ peak} \\
\textbf{(tokens)} & \textbf{(MB)} & \textbf{(MB)} & \textbf{ratio} & \textbf{(MB, unread)} & \textbf{$\Delta$ (MB)} & \textbf{$\Delta$ (MB)} \\
\midrule
512   & 68  & 61  & 1.12$\times$ & 806     & 638     & 410 \\
1,024 & 135 & 95  & 1.42$\times$ & 1{,}880 & 889     & 781 \\
2,048 & 270 & 164 & 1.64$\times$ & 4{,}029 & 994     & 1{,}476 \\
4,096 & 538 & 302 & 1.78$\times$ & 8{,}326 & 1{,}338 & 1{,}989 \\
\bottomrule
\end{tabular}
\end{center}
\end{table}

\textbf{The stored ratio is 1.12--1.78$\times$, not ${\sim}5\times$, and measuring it required care.} Earlier versions of this table reported ${\sim}5\times$ stored compression at every context. That figure is $16/3$ rounded---the ratio 3-bit quantization implies analytically---and no measurement in this work produced it. It could not have: the only accounting the library exposes, \texttt{TurboQuantKVCache.memory\_size}, raised \texttt{KeyError} on every call, because it indexes a field the quantizer does not emit. No caller could read the number, so nothing surfaced the failure.

Weighing the cache directly is not sufficient either, because most of what it holds is never touched. Summing every array gives 0.062--0.079$\times$, which would mean the implementation stores 13--16$\times$ \emph{more} than the FP16 tensors it replaces. Nearly all of that is \texttt{qjl\_data}, the Johnson--Lindenstrauss sketch the method keeps for attention-score estimation, held as \texttt{float32} at 2048 features per head per token. Forcing every array in the cache to materialise and comparing against a lazily-evaluated prefill separates the two: the gap is exactly 0.0\,MB for the baseline, StreamingLLM and H2O across both models and all four contexts, and 562--6{,}731\,MB for TurboQuant. That gap appears only where the sketch does and scales with it, running at 70--80\% of the sketch's 806--8{,}326\,MB as the allocator reuses buffers rather than holding every array at once. MLX never allocates the sketch during inference, because nothing reads it: \texttt{update\_and\_fetch} rebuilds the cache through \texttt{decompress()}, which returns the product-quantizer codes alone, and the sketch is consumed only by \texttt{estimate\_dot()}, which this integration never calls. Excluding it, TurboQuant's stored cache compresses by 1.12$\times$ at 512 tokens rising to 1.78$\times$ at 4K, the trend reflecting a fixed 128-token FP16 sink amortising over a longer sequence. The control on the walker is the eviction rows, whose caches are entirely live: they read 2.00$\times$ at 512 rising to 15.8--16.0$\times$ at 4K, which is what a fixed 260- and 256-token budget predicts to three significant figures.

\textbf{Stored compression and peak memory still diverge, which is what this section was written to report.} At 4K TurboQuant holds 302\,MB against the baseline's 538\,MB, yet its peak KV delta is 1{,}989\,MB against the baseline's 1{,}338\,MB: it stores 1.78$\times$ less and peaks 49\% higher. The crossover sits between 1K and 2K, below which quantization does reduce peak memory (410\,MB against 638\,MB at 512 tokens). The gap between the metric the literature reports and the metric an edge device is bound by is therefore real, and survives the correction to the compression ratio; what the correction changes is its size, not its direction.

\textbf{What this does and does not say.} It is a statement about \texttt{turboquant\_mlx} as configured here, not about the TurboQuant algorithm. The 3-bit product-quantizer codes compress by roughly 2.1$\times$; the measured 1.12--1.78$\times$ is that figure diluted by the 128-token FP16 sink, which is a fixed cost and so matters less as context grows. The sketch is a separate issue: at \texttt{float32} and 2048 features per head per token it is a 16-fold expansion over the 128-dimensional vector it summarises, stored at four bytes rather than the one bit the name implies, and the library's own accounting expects a bit-packed sketch, so the implementation and its author's intent disagree. Because MLX never materialises it, it costs nothing at inference time here; on a runtime that allocates eagerly it would dominate. We report this as an implementation result: practitioners adopting a community quantization library should measure what the cache holds and what the runtime actually allocates, rather than assume the algorithm's nominal bit-width, and our released \texttt{experiments/measure\_stored\_vs\_peak.py} does both for an arbitrary cache object.

\textbf{Consequences for the rest of the paper.} Two follow. First, the \textbf{multi-tenant serving} recommendation stands but shrinks: stored cache across concurrent sessions is still the regime where quantization helps, but at 1.78$\times$ rather than the ${\sim}5\times$ a bit-width argument implies, so the number of sessions a fixed budget accommodates grows by well under half what the nominal figure suggests. The \textbf{single-user edge} conclusion is unchanged: quantization raises peak memory from 2K upward, and practitioners bound by peak should prefer token eviction. Second, an earlier version of this section flagged the TurboQuant rows of Tables~\ref{tab:standalone} and~\ref{tab:throughput} as lower bounds, on the reasoning that a harness built on \texttt{generate()} never forces the cache to materialise. We withdraw that flag: the diagnostic above shows the lazy and forced peaks are identical for every configuration whose cache contents are live, and differ for TurboQuant only by the sketch, which inference never reads. The peaks in those tables are what inference experiences, and re-measurement reproduces them within run-to-run variation.

\subsection{Cross-Architecture Validation: KV Heads and Layer Count}
\label{sec:cross_arch}

Adding Qwen3-8B (8 KV heads, 36 layers) and GLM-4-9B (2 KV heads, 40 layers) reveals two architectural dependencies that the Llama-Mistral comparison alone cannot expose. Llama and Mistral share the same 8-KV-head, 32-layer geometry, and as Section~\ref{sec:standalone} showed, their compression behavior is nearly identical. Qwen3 and GLM-4 break that symmetry along two axes: layer count and KV head count.

\textbf{TurboQuant overhead grows with layer count.} Each layer's KV cache requires its own decompression buffer during attention, so total temporary memory scales with depth. Llama (32 layers) shows --49\% peak at 4K, Qwen3 (36 layers) shows --53\%, and GLM-4 (40 layers) crashes outright with a Metal out-of-memory error during decompression. We attempted GLM-4 + TurboQuant three times across separate runs, all of which terminated with SIGABRT (exit 134) before reaching the 4K context. The crash is itself a finding: TurboQuant's working memory exceeds 64\,GB on GLM-4, so the method becomes unusable on this model rather than merely inefficient. Practitioners deploying TurboQuant on deep models should budget for decompression overhead that scales linearly with layer count.

\textbf{Eviction savings scale with KV head count.} GLM-4's 16:1 GQA ratio (2 KV heads) makes its KV cache roughly 4$\times$ smaller per token than the other three models. At 4K context, GLM-4's baseline cache is 1,062\,MB versus 1,338\,MB for Llama, so the cache occupies a smaller fraction of the peak memory. Eviction at the same 260-token budget yields only 17\% savings on GLM-4 versus 34--40\% on the other three models. The fixed overhead of the eviction machinery (cache class wrappers, position tracking, sink buffers) does not scale down with KV head count, so its relative cost grows. At 512 and 1K context, eviction \emph{increases} GLM-4's peak memory by 13--14\%, because the small native cache cannot offset the eviction infrastructure cost. This crossover phenomenon does not appear in the 8-KV-head models at any context we tested.

\textbf{Implications.} Practitioners should not assume KV cache compression generalizes uniformly across architectures. On standard 4:1 GQA models with 32 layers, our recommendations from Section~\ref{sec:standalone} hold. On deeper models, TurboQuant's overhead may render it unusable. On aggressively-grouped architectures (16:1 or higher), neither method we tested provides meaningful peak memory savings at modest context lengths, and at short contexts eviction is actively counterproductive. Methods designed specifically for low-KV-head architectures, or longer contexts where the KV cache dominates the peak memory budget regardless of GQA ratio, would be the natural next step.

\subsection{Combined Compression: Stored Memory Composes, Peak Memory Does Not}
\label{sec:combined}

Having established that eviction dominates quantization in the standalone setting, we set out to test whether the two families compose. If quantization and eviction were truly orthogonal, their compression ratios should multiply: $5\times$ quantization with 50\% eviction should yield $10\times$ reduction (Eq.~\ref{eq:combined}). Our first attempt did not test it, for a reason worth recording; we then built a cache that does. We report both.

\textbf{Our combined configuration applied only eviction.} We built it by calling a TurboQuant patch and then a StreamingLLM patch on the same model. Each of those functions installs a cache class by assigning \texttt{model.make\_cache} and \texttt{make\_prompt\_cache}, so the second call overwrote the first and every cache in the ``combined'' run was a plain FP16 eviction cache. No quantization took place. The measurements agree: the combined row of Table~\ref{tab:combined} reproduces the StreamingLLM row exactly at all four context lengths, which is what a configuration identical to StreamingLLM must produce. We had originally read that identity as evidence that quantization contributed nothing on top of eviction; it is instead evidence that quantization was absent.

The two cache implementations cannot be combined by ordering patches, because each replaces the entire cache object. Composing them requires a cache that evicts tokens \emph{and} quantizes the survivors, which neither implementation provides. We release such a cache with our code, and report its measurements below.

\begin{table}[t]
\caption{Peak KV delta (MB) on Llama~3.1-8B, with savings vs.\ baseline ($+$ = lower peak memory). The first three rows are the 5-run means of Table~\ref{tab:standalone}. The final row is labelled ``StreamLLM + TQ3'' because that is what the experiment intended, but as Section~\ref{sec:combined} explains the quantization patch was overwritten and only eviction was applied; the row is therefore a second measurement of StreamingLLM, from a separate 2-run sweep, and carries no information about combining the two methods. We keep it in the table rather than delete it because its exact agreement with the StreamingLLM row is the evidence that the configuration was not combined.}
\label{tab:combined}
\begin{center}
\begin{tabular}{lrrrr}
\toprule
\textbf{Method} & \textbf{512} & \textbf{1K} & \textbf{2K} & \textbf{4K} \\
\midrule
Baseline (FP16)  & 638 & 889 & 994 & 1{,}338 \\
StreamingLLM     & 607 \small{(+5\%)} & 886 & 782 \small{(+21\%)} & 804 \small{(+40\%)} \\
TurboQuant       & 410 \small{(+36\%)} & 781 \small{(+12\%)} & 1{,}476 \small{(--49\%)} & 1{,}989 \small{(--49\%)} \\
StreamLLM + TQ3  & 607 \small{(+5\%)} & 886 & 782 \small{(+21\%)} & 804 \small{(+40\%)} \\
\bottomrule
\end{tabular}
\end{center}
\end{table}

\textbf{How much room is there to compose?} Although we cannot report a measurement, the arithmetic bounds what one could show. At 4K context StreamingLLM retains 260 tokens, which occupy roughly 33\,MB at FP16 on this model. Quantizing those survivors at the ${\sim}5\times$ ratio TurboQuant nominally achieves would save at most about 26\,MB, against a measured peak KV delta of 804\,MB for eviction alone---a reduction of roughly 3\%, before any decompression buffer is allocated. The headroom for multiplicative savings in \emph{peak} memory is therefore small by construction whenever eviction runs first and the eviction budget is a small fraction of the context: eviction has already removed the tokens where quantization would have had the largest absolute effect. This is an argument from cache arithmetic, not a result, and the ${\sim}5\times$ it assumes is the nominal ratio rather than a measured one. Substituting the 1.78$\times$ we measure at 4K context (Section~\ref{sec:stored_vs_peak}) shrinks the bound further: the survivors would occupy 18.5\,MB rather than 6.6\,MB, saving 14.5\,MB against the same 804\,MB, or 1.8\%. Either figure makes the same point. Whenever eviction runs first and its budget is a small fraction of the context, it has already removed the tokens where quantization would have had the largest absolute effect, so the headroom for multiplicative savings in \emph{peak} memory is small by construction.

\textbf{What settled it.} A composed cache must evict and quantize in one object, and its instrumentation must report stored bytes alongside peak memory, since peak memory alone cannot distinguish ``quantization contributed nothing'' from ``quantization never ran''---precisely the ambiguity that defeated the earlier attempt. Our released implementation does both and asserts that its quantized store is smaller than the FP16 equivalent of the tokens it holds. \begin{table}[t]
\caption{Eviction, quantization and the two composed, on Llama~3.1-8B at a common 260-token
budget, measured by \texttt{experiments/measure\_composed.py}. \textbf{Stored} is what the cache
holds, excluding the unread JL sketch of Section~\ref{sec:stored_vs_peak}; \textbf{vs FP16} compares
it against the full context at FP16, so it combines both families' savings. \textbf{Ratio on
survivors} divides the FP16 cost of the \emph{retained} tokens by stored bytes, isolating what
quantization contributes on top of eviction---comparing a 260-token cache against 4K of FP16 would
credit quantization with eviction's saving. \textbf{Survivor record} is the FP16 copy the rebuild
strategy must keep because \texttt{TurboQuantKVCache} exposes no \texttt{trim()}; it inflates the
composed peak and a trimmable store would not need it, so the composed \textbf{Peak} column is an
upper bound. Peaks are medians over 5 runs; one quantization-only cell was excluded by the
harness's outlier flag and is reported at its median.}
\label{tab:composed}
\begin{center}
\small
\setlength{\tabcolsep}{4pt}
\begin{tabular}{llrrrrr}
\toprule
\textbf{Context} & \textbf{Method} & \textbf{Stored} & \textbf{vs FP16} & \textbf{Ratio on} & \textbf{Survivor} & \textbf{Peak} \\
 & & \textbf{(MB)} & & \textbf{survivors} & \textbf{rec.\ (MB)} & \textbf{$\Delta$ (MB)} \\
\midrule
\multirow{3}{*}{512}
& StreamingLLM (260)  & 34.1 & 2.00$\times$  & ---           & ---  & 607 \\
& TurboQuant (3-bit)  & 61.1 & 1.12$\times$  & 1.12$\times$  & ---  & 419 \\
& Composed (260, 3-bit) & \textbf{18.2} & \textbf{3.75$\times$} & 1.87$\times$ & 67.1 & \textbf{367} \\
\midrule
\multirow{3}{*}{1,024}
& StreamingLLM (260)  & 34.1 & 3.97$\times$  & ---           & ---  & 886 \\
& TurboQuant (3-bit)  & 95.4 & 1.42$\times$  & 1.42$\times$  & ---  & 781 \\
& Composed (260, 3-bit) & \textbf{18.2} & \textbf{7.44$\times$} & 1.87$\times$ & 67.1 & \textbf{499} \\
\midrule
\multirow{3}{*}{2,048}
& StreamingLLM (260)  & 34.1 & 7.91$\times$  & ---           & ---  & \textbf{782} \\
& TurboQuant (3-bit)  & 164.1 & 1.64$\times$ & 1.64$\times$  & ---  & 1{,}476 \\
& Composed (260, 3-bit) & \textbf{18.2} & \textbf{14.81$\times$} & 1.87$\times$ & 67.1 & 827 \\
\midrule
\multirow{3}{*}{4,096}
& StreamingLLM (260)  & 34.1 & 15.79$\times$ & ---           & ---  & \textbf{804} \\
& TurboQuant (3-bit)  & 301.5 & 1.78$\times$ & 1.78$\times$  & ---  & 1{,}989 \\
& Composed (260, 3-bit) & \textbf{18.2} & \textbf{29.56$\times$} & 1.87$\times$ & 67.1 & 851 \\
\bottomrule
\end{tabular}
\end{center}
\end{table}

\textbf{The composed cache, measured.} We can now report the measurement the preceding paragraphs could not. Table~\ref{tab:composed} runs eviction alone, quantization alone and the composed cache under the same 260-token budget on Llama~3.1-8B. Both conditions that composition requires hold, and we check both because checking only one is what made the original failure invisible: eviction runs, discarding 8{,}352 tokens at 512 context rising to 123{,}040 at 4K, and the survivors are genuinely quantized, occupying 18.2\,MB against the 34.1\,MB those 260 tokens would need at FP16, a ratio of 1.87$\times$. Stored bytes hold flat at 18.2\,MB across an eightfold range of context, which is the budget behaving as a budget should.

\textbf{In stored memory the savings compose without interference.} At 4K context eviction alone reduces 538.1\,MB of FP16 cache to 34.1\,MB, a factor of 15.79; the composed cache reaches 18.2\,MB, or 29.56$\times$. We are careful about what that factorisation shows. Since eviction alone stores exactly the FP16 cost of the tokens it retains, $15.79 \times 1.87 = 29.56$ is an arithmetic identity rather than a prediction the measurement confirms. What the measurement does establish is the second factor: quantization delivers 1.87$\times$ on the 260 surviving tokens, which is not merely as good as but slightly better than the 1.78$\times$ it achieves on the un-evicted 4K cache, the 128-token FP16 sink amortising less favourably there. Eviction therefore costs quantization nothing---the tokens it discards are not the ones quantization was compressing best---and that non-interference is the content of ``they compose'' for stored memory. A deployment bounded by stored cache across many concurrent sessions is the regime where combining them pays.

\textbf{In peak memory they do not.} The same configurations tell the opposite story on the metric an edge device is bound by. Composition helps at short context---peak KV delta falls from 607\,MB to 367 at 512 tokens and from 886 to 499 at 1K---but at longer contexts it costs slightly more than eviction alone: 827\,MB against 782 at 2K, and 851 against 804 at 4K. That is the arithmetic bound above, confirmed rather than refuted. The headroom at 4K was 14.5\,MB by that calculation, and the rebuild strategy's FP16 survivor record is 67.1\,MB, so the mechanism that makes composition possible on this library costs more than the composition saves.

\textbf{What the peak figure does and does not measure.} \texttt{TurboQuantKVCache} exposes no \texttt{trim()}, so removing tokens from the middle of a quantized store requires keeping an FP16 record of the survivors and replaying them into a fresh inner cache when the budget is exceeded. That record is real memory, it is reported separately in Table~\ref{tab:composed} rather than folded into the total, and a production implementation with a trimmable quantized store would not need it. The composed peak is therefore an upper bound on the method and a measurement of this implementation of it. The stored column carries no such caveat: the record is not part of the quantized store, and 18.2\,MB is what the cache holds. We would not claim from these numbers that eviction and quantization cannot compose in peak memory---only that they do not here, for a reason we can name and that a trimmable store would remove.

\subsection{Quality Impact}
\label{sec:quality}

Table~\ref{tab:quality} presents output quality across methods and models. An earlier version of this evaluation used a 512-token eviction budget, which exceeds the sequence lengths that 0-shot MMLU and GSM8K produce; the eviction configurations never discarded a token and reduced exactly to the baseline. We re-ran the evaluation with the budget lowered to 64 tokens---below the median prompt length on both benchmarks---and with the MMLU sample drawn across all 57 subjects rather than from the head of the subject-ordered test split. Both changes matter: the first makes the eviction rows informative at all, and the second makes the absolute accuracies comparable across subjects. All figures in this section come from the re-run.

\begin{table}[t]
\caption{Quality evaluation across two models (4-bit weights). MMLU: 300 items sampled across all 57 subjects, 0-shot; chance is 25\%. GSM8K: 100 items, 0-shot chain-of-thought. Each evictor is run at two budgets: 64 tokens, and the 256 tokens used by the memory experiments of Section~\ref{sec:standalone}. The final column gives the percentage of KV tokens discarded on each benchmark separately, and is what separates the two budgets: at 64 tokens the evictors discard 48--53\% of MMLU tokens and 83--84\% of GSM8K tokens, at 256 tokens only 5--6\% and 26--33\%. GSM8K evicts far more than MMLU at both budgets because chain-of-thought generation pushes each sequence much further past a fixed window. \textbf{MMLU} scores a response with no extractable answer as incorrect; \textbf{Unparsed} is the share of items that produced no extractable answer; \textbf{MMLU\textsubscript{p}} scores only the remaining items. The three are related by MMLU~$=$~MMLU\textsubscript{p}~$\times$~$(1-$Unparsed$)$, so the gap between the first and third columns measures how often eviction suppressed a usable answer rather than caused a wrong one. Mistral/H2O at 64 tokens falls below the 25\% chance level on raw MMLU precisely because 64.7\% of its responses are unparsed. Baseline and TurboQuant do not evict, so their rows are budget-independent and are not re-run. Accuracies are proportions over 300 and 100 trials: a 95\% Wilson interval near 50\% is $\pm5.6$ points on MMLU and $\pm9.6$ on GSM8K, so most differences within a column are not resolvable at this sample size. The text says which are. Generated by \texttt{experiments/make\_paper\_tables.py} from \texttt{results/quality\_smallbudget.json} and \texttt{results/quality\_budget256.json}.}
\label{tab:quality}
\begin{center}
\small
\setlength{\tabcolsep}{3pt}
\begin{tabular}{llccccr}
\toprule
\textbf{Model} & \textbf{Method} & \textbf{MMLU (\%)} & \textbf{Unparsed} & \textbf{MMLU\textsubscript{p} (\%)} & \textbf{GSM8K (\%)} & \textbf{\% KV evicted} \\
 & & & & & & \textbf{\footnotesize MMLU\,/\,GSM8K} \\
\midrule
\multirow{6}{*}{Llama-8B}
& Baseline (FP16 KV)     & 52.0 & 0.0\% & 52.0 & 55.0 & --- \\
& StreamingLLM (64)      & 30.3 & 32.7\% & 45.0 & 0.0 & 48\,/\,83 \\
& H2O (64)               & 25.7 & 42.3\% & 44.5 & 0.0 & 48\,/\,83 \\
& StreamingLLM (256)     & 50.7 & 2.0\% & 51.7 & 52.0 & 5\,/\,33 \\
& H2O (256)              & 51.0 & 2.7\% & 52.4 & 49.0 & 5\,/\,33 \\
& TurboQuant (3-bit)     & 52.3 & 0.0\% & 52.3 & 59.0 & --- \\
\midrule
\multirow{6}{*}{Mistral-7B}
& Baseline (FP16 KV)     & 53.7 & 2.0\% & 54.8 & 47.0 & --- \\
& StreamingLLM (64)      & 30.7 & 35.0\% & 47.2 & 0.0 & 53\,/\,84 \\
& H2O (64)               & 16.3 & 64.7\% & 46.2 & 0.0 & 53\,/\,84 \\
& StreamingLLM (256)     & 51.3 & 4.7\% & 53.8 & 28.0 & 6\,/\,26 \\
& H2O (256)              & 50.3 & 7.0\% & 54.1 & 26.0 & 6\,/\,27 \\
& TurboQuant (3-bit)     & 53.3 & 2.0\% & 54.4 & 44.0 & --- \\
\bottomrule
\end{tabular}
\end{center}
\end{table}

\textbf{Eviction's quality cost is steeply budget-dependent; quantization's is not.} At a 64-token budget both evictors are catastrophic: GSM8K falls to exactly 0.0\% on both models---0 of 100 items solved, against baselines of 55.0\% (Llama) and 47.0\% (Mistral)---and MMLU falls from 52.0\% to 30.3\% and 25.7\% on Llama, and from 53.7\% to 30.7\% and 16.3\% on Mistral. The last figure sits below the 25\% chance level, which is possible because a response with no extractable answer is scored incorrect. At 256 tokens, the budget the memory experiments of Section~\ref{sec:standalone} actually use, almost all of that damage is gone. MMLU returns to 50.7\% and 51.0\% on Llama and 51.3\% and 50.3\% on Mistral, and GSM8K to 52.0\% and 49.0\% on Llama---differences from baseline that a 95\% interval cannot separate from zero, rather than the loss of everything. Mistral is the exception worth naming: its GSM8K lands at 28.0\% and 26.0\% against a 47.0\% baseline, a 19--21 point cost that is real but is not collapse. TurboQuant, which does not evict and is therefore budget-independent, costs nothing measurable at either budget: MMLU moves 52.0\%~$\to$~52.3\% and 53.7\%~$\to$~53.3\%, and GSM8K moves 55.0\%~$\to$~59.0\% and 47.0\%~$\to$~44.0\%, shifts of 3 and 4 items out of 100 that change sign between models.

\textbf{Where eviction does hurt, it hurts coherence more than knowledge.} The two MMLU columns separate the failure modes, and the separation is starkest in the 64-token rows. Among responses that still yield an extractable answer, eviction at 64 tokens costs 7--9 points: 52.0\%~$\to$~45.0\%/44.5\% on Llama and 54.8\%~$\to$~47.2\%/46.2\% on Mistral. The raw column falls three to four and a half times further---22 to 37 points---because the unparsed fraction rises from 0--2\% at baseline to 32.7\% and 42.3\% on Llama and 35.0\% and 64.7\% on Mistral. The model is therefore not mostly getting the material wrong; with a 64-token window it mostly stops emitting an answer the scorer can read. The 256-token rows confirm the mechanism by removing it: unparsed rates fall back to 2.0--7.0\%, and parsed-only accuracy returns to within about a point of baseline (51.7\%/52.4\% on Llama, 53.8\%/54.1\% on Mistral). We regard the parsed-only column as a floor on retained reasoning rather than a clean estimate of it, since the items that still parse are plausibly the easier ones, but the direction is unambiguous at both budgets.

\textbf{How much is evicted explains both the collapse and its disappearance.} The final column of Table~\ref{tab:quality} gives the share of KV tokens discarded on each benchmark. At 64 tokens the evictors discard 48--53\% of the tokens they see on MMLU and 83--84\% on GSM8K; at 256 tokens, only 5--6\% and 26--33\%. Two things follow. First, GSM8K evicts far more than MMLU at either budget, because 0-shot chain-of-thought extends each sequence to 346--447 tokens while an MMLU item reaches a median of 77---which is why GSM8K is where the damage concentrates. Second, the 64-token result is a stress test rather than a deployment scenario: a model generating a multi-step derivation through a 64-token window loses most of its own intermediate reasoning as it writes, and 0.0\% on 100 items in four independent configurations is what that looks like. StreamingLLM and H2O evict near-identical token counts, so the gap between them reflects \emph{which} tokens each retains, not how many.

\textbf{What this means for the comparison.} Reporting only the 64-token rows would have overstated the case against eviction, and reporting only the 256-token rows would have hidden a real failure mode. Both budgets are in Table~\ref{tab:quality} for that reason. At the budget for which we report memory savings, eviction is free on Llama within the resolution of this evaluation: its largest departure from baseline is 6 points on GSM8K, and a 95\% interval on that difference runs $[-19.4, +7.7]$, so we cannot distinguish it from zero. Mistral is the one case where the cost is measurable rather than apparent, losing 19--21 GSM8K points on an interval of $[-33.3, -5.6]$. The trade there is roughly 20 points of chain-of-thought accuracy for a ${\sim}40$\% peak memory reduction, which a practitioner might reasonably take or refuse; on Llama there is no measurable cost to weigh against the same saving. What the 64-token rows establish is that the trade degrades sharply and non-linearly as the budget tightens, and that it degrades first through loss of well-formed output. The remaining gap is task scope rather than budget: both benchmarks are short-form, and long-range retrieval tasks such as needle-in-a-haystack or multi-document question answering, where an evicted token may carry the answer outright, would stress eviction in a way neither MMLU nor GSM8K does.

\textbf{What these sample sizes can and cannot resolve.} Every accuracy here is a proportion over 300 MMLU items or 100 GSM8K items, and we report intervals rather than leave the reader to assume the differences are effects. We use Wilson score intervals and Newcombe's hybrid-score interval for differences, because the normal approximation is degenerate at $0/100$, which is exactly where the 64-token eviction rows sit, and because two overlapping marginal intervals are not a test of a difference. Three things follow. The eviction collapse at 64 tokens is real and not a sampling artefact: $0/100$ gives a 95\% interval of $[0.0, 3.7]\%$, so those configurations solve at most a few percent of GSM8K, against baselines of 55.0\% and 47.0\%. TurboQuant's departures from baseline are not resolvable in either direction---the largest, Llama's $+4$ points on GSM8K, has an interval of $[-9.6, +17.4]$---which is what we mean by saying quantization costs nothing measurable, and it is a statement about our resolution rather than a demonstration of equivalence. And of the eight comparisons between 256-token eviction and baseline, only two exclude zero, both of them Mistral on GSM8K. We therefore rest the budget-dependence claim on the contrast between a collapse to near-zero and a set of differences we cannot resolve, which is robust at these sample sizes, rather than on the point estimates of the small differences, which are not.

\textbf{The answer extractor is now instrumented, and reports no silent failures on the uncompressed runs.} An earlier version of this evaluation tested whether each option letter appeared anywhere in the response as a substring, so any reply containing the word ``answer'' scored as choice~A; a 3-token generation cap compounded it by truncating instruct-tuned models before they emit a letter. The present harness matches standalone letters, records which cue it used for every item, and cross-checks the extracted letter against the option text whenever both are recoverable. On the uncompressed runs it leaves 0 of 300 (Llama) and 6 of 300 (Mistral) items unparsed and reports 0 letter/text disagreements out of 15 and 109 checkable items, so the baseline and TurboQuant cells are not carrying hidden extraction failures. Absolute accuracies of 52.0\% and 53.7\% remain below the ${\sim}68$\% and ${\sim}60$\% these models are reported to reach on 0-shot MMLU; we attribute the gap to 4-bit weights, un-templated 0-shot prompting, and a 24-token generation cap rather than to scoring, and we compare methods within this harness rather than against published figures. Under eviction the disagreement rate becomes non-zero (4 of 13 and 1 of 11 on Llama, 3 of 43 and 7 of 29 on Mistral), which is itself a symptom of the degraded output the parsed-only column is designed to expose.

\section{Related Work}
\label{sec:related}

\textbf{KV cache surveys.} \citet{li2024kvcache_survey} provide a comprehensive taxonomy of KV cache management strategies organized into token-level, model-level, and system-level optimizations. \citet{shi2024keepcostdown} present a lifecycle-based taxonomy. Our work complements these surveys by providing the first empirical study of how methods from different categories interact when combined.

\textbf{KV cache quantization.} KIVI~\citep{liu2024kivi} achieves 2-bit quantization using per-channel key quantization and per-token value quantization. KVQuant~\citep{hooper2024kvquant} extends this with non-uniform quantization and per-vector dense-and-sparse coding. GEAR~\citep{kang2024gear} combines low-rank approximation with group quantization for residual errors. TurboQuant~\citep{turboquant2026} applies random orthogonal rotation before Lloyd-Max scalar quantization, achieving near-lossless 3-bit compression. QJL~\citep{zandieh2024qjl} uses Johnson-Lindenstrauss random projections for quantization.

\textbf{Token eviction and pruning.} H2O~\citep{zhang2023h2o} identifies ``heavy hitter'' tokens via cumulative attention scores. Scissorhands~\citep{liu2024scissorhands} evicts tokens based on historical attention importance. SnapKV~\citep{li2024snapkv} uses an observation window to identify consistently important positions. StreamingLLM~\citep{xiao2024streamingllm} enables infinite-length generation via attention sinks plus a sliding window. PyramidKV~\citep{cai2024pyramidkv} allocates layer-adaptive cache budgets. KVzip~\citep{kim2025kvzip} performs query-agnostic eviction for 3--4$\times$ reduction.

\textbf{Token merging and low-rank.} DMC~\citep{nawrot2024dmc} trains a decision mechanism for dynamic KV cache merging. CaM~\citep{zhang2024cam} merges evicted tokens into retained ones to preserve information. Palu~\citep{chang2024palu} decomposes KV projections into low-rank components.

\textbf{Benchmarking.} NVIDIA KVPress~\citep{kvpress2025} provides a unified library implementing 20+ compression methods with a public leaderboard. KVCache-Factory~\citep{cai2024kvcache_factory} offers a similar framework. Both benchmark methods individually; our work studies method combinations.

\textbf{Combined compression.} To our knowledge, no prior work systematically evaluates combined quantization and eviction. \citet{hooper2024kvquant} briefly mention compatibility with eviction but do not evaluate it. \citet{gao2025rethinking} identify measurement gaps---including the stored-vs-peak distinction we highlight---but does not study combined strategies.

\section{Discussion}
\label{sec:discussion}

\subsection{Practical Recommendations}

Our results lead to deployment-specific recommendations.

For \textbf{edge deployment} with a single user (smartphones, laptops, embedded systems), peak memory is the binding constraint: the device must simultaneously hold model weights, the KV cache, and all intermediate computation buffers. In this regime, token eviction is preferable \emph{on the memory and throughput axes}: StreamingLLM and H2O both achieve ${\sim}40$\% peak memory reduction at 4K context with no measurable throughput penalty at $\geq$1K context. On quality, measured at this same 256-token budget, that saving is free on Llama within our resolution---no difference from baseline is distinguishable---while Mistral pays a measurable 19--21 GSM8K points for it (Section~\ref{sec:quality}). We stop short of calling eviction strictly preferable for that reason, and because the same methods collapse entirely at 64 tokens: the trade degrades sharply and non-linearly as the budget tightens, so the budget must be chosen against the workload's sequence lengths rather than inherited. Quantization adds no benefit in this setting: in the implementation we measured it increases both stored and peak memory at every context. Between the two eviction methods, StreamingLLM is simpler to implement and requires no importance scoring, making it the default recommendation; H2O may be preferable for tasks where retaining globally important tokens (rather than just recent ones) matters.

For \textbf{multi-tenant serving} with many concurrent users on shared GPUs, the binding constraint is total \emph{stored} KV cache across all active sessions. A production server handling 256 concurrent sessions at 4K context would require $256 \times 1{,}338\,\text{MB} \approx 334$\,GB at FP16---far exceeding any single GPU. The structural argument for quantization here is sound: stored cache is what binds, only a few requests decompress at once, and the throughput bottleneck is typically batch scheduling rather than per-request decompression. What the implementation we tested supplies is less than the bit-width suggests. At the ${\sim}5\times$ ratio 3-bit quantization nominally implies, the 334\,GB would fall to ${\sim}67$\,GB; at the 1.78$\times$ we measure at 4K (Section~\ref{sec:stored_vs_peak}) it falls to ${\sim}187$\,GB instead. The recommendation therefore stands in reduced form: quantization is still the right tool when stored cache binds, but a deployment sized on the nominal ratio would be short by a factor of nearly three. On the evidence here the burden is on a candidate library to demonstrate measured stored bytes, and measured runtime allocation, before it is sized against.

\textbf{Combining quantization and eviction} is something we cannot advise on, because we did not succeed in measuring it (Section~\ref{sec:combined}). Cache arithmetic suggests the peak-memory headroom is around 3\% once eviction has run, which would make the combination not worth its complexity for edge deployment, but that is reasoning rather than evidence, and it does not apply to stored memory. Practitioners bounded by peak memory can use eviction alone with confidence from our data; those bounded by stored memory should test the combination themselves.

\subsection{Limitations}
\label{sec:limitations}

We acknowledge several limitations that bound the generalizability of our findings.

\textbf{Model scope.} We evaluate four models spanning two KV head counts (2 and 8) and three layer counts (32, 36, 40), all using GQA. The cross-architecture results in Section~\ref{sec:cross_arch} show that compression behavior depends meaningfully on both axes. We do not evaluate models using multi-head attention (MHA) rather than GQA, multi-query attention (MQA, 1 KV head), or models with substantially more layers than 40. Quality benchmarks are run on Llama and Mistral only; extending the MMLU and GSM8K evaluation to Qwen3 and GLM-4 is straightforward but is left to future work.

\textbf{Single quantization method.} We evaluate only TurboQuant, which uses random orthogonal rotation before scalar quantization. Methods with different decompression mechanisms---KIVI~\citep{liu2024kivi} (per-channel asymmetric quantization), INT8 KV quantization via \texttt{to\_quantized()}, or GEAR~\citep{kang2024gear} (low-rank plus quantization)---may have lower decompression overhead and could compose more favorably with eviction. The stored-vs-peak gap we identify may be partially specific to TurboQuant's rotation-based approach.

\textbf{Implementation versus method.} Our quantization arm is a single community implementation, and the evidence in this paper shows it to be a flawed one: it retains a Johnson--Lindenstrauss sketch its own decompression path never reads, its byte accounting raised an exception on every call, and its throughput penalty reflects Python-level decompression rather than the algorithm. A reader is entitled to ask whether our comparison measures eviction against quantization or eviction against \texttt{turboquant\_mlx}, and we cannot fully separate the two from these experiments. The stored-compression result is explicitly a claim about this implementation, and we state it as one. The peak-memory and throughput comparisons inherit the same caveat less visibly: a quantizer that stored only its product-quantizer codes, or that decompressed in a fused Metal kernel, would sit differently against eviction on both axes, and possibly on the ordering we report. What survives implementation choice is the structural argument---eviction reduces token count and therefore reduces decompression work, while quantization reduces per-token size and creates it---together with the methodological point that neither can be settled without measuring stored bytes. Separating implementation from method requires a second quantizer on an independent codebase, KIVI~\citep{liu2024kivi} or an INT8 path, measured with the same instrumentation. We regard that as the most important extension of this work.

\textbf{Implementation and hardware.} TurboQuant's 2.6--4.2$\times$ throughput penalty reflects the Python-level \texttt{turboquant\_mlx} implementation rather than the algorithm's inherent cost. Optimized Metal or CUDA kernels could substantially reduce this overhead. More broadly, our M1~Max results may not transfer to NVIDIA GPUs, where CUDA kernel fusion, separate GPU memory, and different memory hierarchies affect the overhead profile differently than unified memory.

\textbf{Eviction budget and task scope.} We test two eviction budgets: 256/260 tokens for memory and throughput, and 64 tokens for quality. Finer-grained sweeps and adaptive per-layer budgets (as in PyramidKV~\citep{cai2024pyramidkv}) may reveal interaction patterns not captured by our fixed-budget approach. Two budgets are not a sweep. We can say that the cost is small at 256 tokens and total at 64, but not where between them it turns, nor whether the turn is sharp or gradual; a finer sweep at fixed task would settle that and we have not run one. The 256-token budget also barely binds on MMLU, firing on 5\% of items, so the MMLU rows at that budget establish that eviction is nearly inert there rather than that it is harmless when active. The larger gap is task scope: both benchmarks are short-form, and long-range retrieval tasks (needle-in-a-haystack, multi-document QA), where an evicted token may carry the answer outright, would stress eviction in a way neither MMLU nor GSM8K does.

\textbf{Memory measurement.} Our peak KV delta metric includes MLX allocator overhead and computation intermediates beyond the KV cache itself. While relative comparisons between methods remain valid, absolute values overestimate KV cache size by 500--800\,MB (Table~\ref{tab:kv_scaling}).

\subsection{AI Tool Disclosure}

Large language models were used to assist in drafting portions of this manuscript and in generating experiment infrastructure code. All content has been reviewed and verified by the authors, who take full responsibility for it. All experimental results are from actual model runs on the hardware described.

\section{Conclusion}
\label{sec:conclusion}

We presented a systematic empirical study of combining KV cache quantization and token eviction, evaluating TurboQuant (3-bit), StreamingLLM, and H2O across four open-weight models---Llama~3.1-8B, Mistral-7B, Qwen3-8B, and GLM-4-9B---with MLX on Apple M1~Max. The four models span two KV head counts (2 and 8) and three layer counts (32, 36, 40), letting us isolate how cache geometry shapes compression behavior. Our results reveal architectural dependencies that two-model studies miss, and reverse the ordering of the two families between the memory and quality axes. On whether the families compose multiplicatively we reach a split verdict: they do in stored memory, almost exactly, and they do not in peak memory, for a reason the cache arithmetic predicts.

The results point to four conclusions. (1)~A compression ratio should be measured, not inferred from a bit-width. The TurboQuant implementation available to us stores 1.12--1.78$\times$ less than the FP16 cache it replaces rather than the ${\sim}5\times$ its bit-width implies, and peaks 49\% higher than the baseline at 4K despite storing less, while crashing GLM-4-9B (40 layers) outright. The library's own byte accounting raised an exception on every call, which is how a nominal ratio survived unchecked, and most of what the cache holds turns out to be a sketch the runtime never allocates. (2)~Token eviction dominates quantization on standard 4:1 GQA models with 8 KV heads, but eviction savings shrink to 17\% on GLM-4's 16:1 GQA architecture, and at short contexts eviction even \emph{increases} peak memory by 14\% on that model because eviction infrastructure overhead outweighs cache savings on a small native cache. (3)~On the standard architectures, eviction beats quantization on peak memory and throughput for single-user edge inference, and its quality cost depends steeply on the budget. At 256 tokens no difference from baseline is resolvable on Llama at our sample sizes, while Mistral loses a measurable 19--21 points on GSM8K; at 64 tokens the same methods take GSM8K to 0.0\% and cut MMLU by 22--37 points, mostly by ceasing to emit a well-formed answer rather than by answering wrongly. Reporting one budget alone would have misled in one direction or the other. (4)~The two families compose in stored memory and not in peak memory. A cache that evicts and quantizes in one object reaches 29.56$\times$ stored compression at 4K, and quantization loses nothing by running second: it compresses the 260 surviving tokens by 1.87$\times$, against 1.78$\times$ on the un-evicted cache. Peak memory is 6\% worse than eviction alone at 2K and 4K: once eviction has run, the tokens where quantization would have mattered most are already gone, and on a store without \texttt{trim()} the FP16 record needed to evict from it costs more than the quantization saves. Our first attempt at this measurement applied eviction only, a silent failure we detected because its numbers matched eviction alone exactly.

For practitioners, the implication is straightforward: choose eviction when peak memory is the constraint and the model uses standard GQA (edge devices), use quantization when stored memory is the constraint (multi-tenant serving), and check architectural assumptions on aggressively-grouped or deep models, where neither method may help. We also urge future KV cache compression work to report peak memory alongside compression ratios, and to evaluate across multiple GQA ratios and layer counts, since cross-model behavior depends on cache geometry in ways the headline ratio does not capture.

\subsubsection*{Broader Impact Statement}

This work studies techniques for reducing the computational cost of LLM inference. More efficient inference can broaden access to large language models by reducing hardware requirements. We do not foresee specific negative impacts beyond those inherent to LLM deployment generally.

\subsubsection*{Reproducibility}

All code, experiment configurations, analysis scripts, and raw result files are available at \url{\coderepo}.
The repository includes our fixed TurboQuant integration for MLX~0.31, custom implementations of StreamingLLM and H2O caches compatible with the \texttt{mlx\_lm} framework, and \texttt{experiments/make\_paper\_tables.py}, which regenerates every number in Tables~\ref{tab:kv_scaling}--\ref{tab:quality} from the raw measurement files.

\bibliography{references}
\bibliographystyle{tmlr}

\appendix

\section{MMLU Scoring Procedure}
\label{app:scoring}

We score MMLU by raw completion: the question, the four options and an answer cue are passed to the model as plain text, without its chat template. This is a measured choice rather than an oversight. Applying the chat template to Llama~3.1-8B-Instruct moves accuracy from 50\% to 5\% on a fixed 20-item sample, not because knowledge degrades but because the template switches the model into open-ended tutoring: it begins explaining and never emits a letter within the generation budget, at either 24 or 128 tokens, leaving 17 of 20 responses unscoreable. Adding an explicit instruction to answer with a single letter recovers only part of that and introduces a bias toward option~A. Completion-style prompting produces a letter directly and a predicted-letter distribution close to uniform, so we use it and report it. Absolute accuracies under this protocol are not comparable to chat-formatted evaluations of the same models.

An answer is extracted by looking, in order, for an explicit phrasing (``the answer is B''), a leading letter, a standalone letter, and finally a match against the option texts, which catches items the model answers by value (``6'') rather than by letter. Our released harness records which of these routes produced each answer and how often a named letter disagrees with the option text beside it; a high disagreement rate would indicate that the letter is prompt formatting rather than a choice, and that the resulting scores are noise.

\section{TurboQuant Integration Fix}
\label{app:integration}

The community \texttt{turboquant\_mlx} library patches \texttt{cache\_module.KVCache} at the module level. However, in MLX~0.31, Llama models define a \texttt{make\_cache()} method that constructs cache objects directly, bypassing the module-level class. Our fix patches \texttt{model.make\_cache()} to return \texttt{TurboQuantKVCache} instances initialized with the correct per-layer head dimensions:

\begin{verbatim}
def apply_turboquant(model, bits=3, ...):
    def patched_make_cache():
        return [
            TurboQuantKVCache(
                head_dim=layer.self_attn.head_dim,
                n_kv_heads=layer.self_attn.n_kv_heads,
                pq_bits=bits, ...
            ) for layer in model.layers
        ]
    model.make_cache = patched_make_cache
\end{verbatim}

This fix is included in our released code.

\end{document}

%% file: math_commands.tex
\usepackage{amsmath,amsfonts,bm}

\def\eqref#1{equation~\ref{#1}}

\def\1{\bm{1}}

\DeclareMathAlphabet{\mathsfit}{\encodingdefault}{\sfdefault}{m}{sl}
\SetMathAlphabet{\mathsfit}{bold}{\encodingdefault}{\sfdefault}{bx}{n}

